\pdfoutput=1

\documentclass[twocolumn,notitlepage,prx,superscriptaddress,longbibliography,floatfix,nofootinbib]{revtex4-2}
\usepackage{textcomp}
\usepackage{graphicx}
\usepackage{float}
\usepackage{latexsym,amssymb,bm,euscript}
\usepackage{color}
\usepackage{subfigure}
\usepackage{epstopdf}
\usepackage[colorlinks=true,linkcolor=blue,citecolor=blue]{hyperref}
\usepackage{hyperref}
\usepackage{soul}
\usepackage[normalem]{ulem}
\usepackage{mathrsfs}
\usepackage{amsfonts,amsmath}
\usepackage{xspace}
\usepackage{natbib}
\usepackage{ulem}
\usepackage{etoolbox}
\usepackage{tikz}
\usepackage{physics}
\usepackage{siunitx}

\graphicspath{{figures/}}

\begin{document}

\title{Isentropic doping as a cooling resource for Fermi-Hubbard quantum simulators}

\author{Dai-Wei Qu\textsuperscript{*}}
\affiliation{Arnold Sommerfeld Center for Theoretical Physics and Center for NanoScience,
Ludwig-Maximilians-Universit\"at M\"unchen, M\"unchen D-80333, Germany}
\affiliation{Department of Physics, Ludwig-Maximilians-Universit\"at M\"unchen, M\"unchen D-80799, Germany}
\affiliation{Munich Center for Quantum Science and Technology (MCQST),
Schellingstr. 4, M\"unchen D-80799, Germany}

\author{Liyang Qiu\textsuperscript{*,\textdagger}}
\affiliation{Max Planck Institute of Quantum Optics,
Hans-Kopfermann-Str.1, Garching D-85748, Germany}
\affiliation{Munich Center for Quantum Science and Technology (MCQST),
Schellingstr. 4, M\"unchen D-80799, Germany}

\author{Luca Muscarella}
\affiliation{Max Planck Institute of Quantum Optics,
Hans-Kopfermann-Str.1, Garching D-85748, Germany}
\affiliation{Munich Center for Quantum Science and Technology (MCQST),
Schellingstr. 4, M\"unchen D-80799, Germany}

\author{Sayantan Roy}
\affiliation{Arnold Sommerfeld Center for Theoretical Physics and Center for NanoScience,
Ludwig-Maximilians-Universit\"at M\"unchen, M\"unchen D-80333, Germany}
\affiliation{Department of Physics, Ludwig-Maximilians-Universit\"at M\"unchen, M\"unchen D-80799, Germany}
\affiliation{Munich Center for Quantum Science and Technology (MCQST),
Schellingstr. 4, M\"unchen D-80799, Germany}

\author{Robin Groth}
\affiliation{Max Planck Institute of Quantum Optics,
Hans-Kopfermann-Str.1, Garching D-85748, Germany}
\affiliation{Munich Center for Quantum Science and Technology (MCQST),
Schellingstr. 4, M\"unchen D-80799, Germany}

\author{Andreas von Haaren}
\affiliation{Max Planck Institute of Quantum Optics,
Hans-Kopfermann-Str.1, Garching D-85748, Germany}
\affiliation{Munich Center for Quantum Science and Technology (MCQST),
Schellingstr. 4, M\"unchen D-80799, Germany}

\author{Titus Franz}
\affiliation{Max Planck Institute of Quantum Optics,
Hans-Kopfermann-Str.1, Garching D-85748, Germany}
\affiliation{Munich Center for Quantum Science and Technology (MCQST),
Schellingstr. 4, M\"unchen D-80799, Germany}

\author{Philipp M. Preiss}
\affiliation{Max Planck Institute of Quantum Optics,
Hans-Kopfermann-Str.1, Garching D-85748, Germany}
\affiliation{Munich Center for Quantum Science and Technology (MCQST),
Schellingstr. 4, M\"unchen D-80799, Germany}

\author{Immanuel Bloch}
\affiliation{Max Planck Institute of Quantum Optics,
Hans-Kopfermann-Str.1, Garching D-85748, Germany}
\affiliation{Munich Center for Quantum Science and Technology (MCQST),
Schellingstr. 4, M\"unchen D-80799, Germany}
\affiliation{Department of Physics, Ludwig-Maximilians-Universit\"at M\"unchen, M\"unchen D-80799, Germany}

\author{Jan von Delft}
\affiliation{Arnold Sommerfeld Center for Theoretical Physics and Center for NanoScience,
Ludwig-Maximilians-Universit\"at M\"unchen, M\"unchen D-80333, Germany}
\affiliation{Department of Physics, Ludwig-Maximilians-Universit\"at M\"unchen, M\"unchen D-80799, Germany}
\affiliation{Munich Center for Quantum Science and Technology (MCQST),
Schellingstr. 4, M\"unchen D-80799, Germany}

\begin{abstract}
Ultracold fermions in optical lattices realise the Hubbard model with microscopic control, yet accessing temperatures relevant to stripes and superconductivity remains a challenge.
Because these systems are isolated, adiabatic manipulation conserves entropy rather than temperature.
Here we show that isentropic doping itself provides a powerful cooling resource for Fermi-Hubbard quantum simulators.
Using thermal tensor networks, we compute the entropy landscape of the doped Hubbard model,
establishing a quantitative framework for predicting and optimising state preparation.
At fixed temperature, entropy rises steeply upon doping. At fixed entropy, temperature therefore drops rapidly, reaching a minimum near $1/8$ doping.
Stripe correlations there emerge at roughly the same entropy scale as strong antiferromagnetic correlations at half filling, which is already accessible experimentally.
This doping-induced cooling persists across a broad range of interactions and next-nearest-neighbour hopping.
We validate the isentropic picture experimentally using a lithium quantum gas microscope.
The measured spin correlations across doping are described by a common entropy per particle, but not by a common temperature.
Guided by this landscape, we implement a system--reservoir protocol that conserves particle number and entropy,
which cools the system to $T/t\approx0.1$ around $1/8$ doping, advancing access to the regime where stripe order and superconductivity may compete.
\end{abstract}

\maketitle
{\renewcommand{\thefootnote}{}\footnotetext{\textsuperscript{*}These authors contributed equally to this work.\\
\textsuperscript{\textdagger}Corresponding author: \href{mailto:liyang.qiu@mpq.mpg.de}{liyang.qiu@mpq.mpg.de}}}

The two-dimensional Fermi-Hubbard model is widely believed to capture the essential physics of the cuprate superconductors~\cite{LeeNagaosaWen2006}.
Upon doping, stripe orders~\cite{Tranquada1995LBCO,Kivelson2003Stripes,Zheng2017Stripes,Wietek2021Stripes,Xu2022GroundStripes} and possibly $d$-wave superconductivity~\cite{Jiang2019Science,Qin2020NoSC,Jiang2024Hubbard6leg,Xu2024Coexistence,Jiang2026Competition} compete within a narrow energy window that state-of-the-art numerical methods struggle to resolve, making experimental input highly valuable.
Ultracold fermions in optical lattices realise the Hubbard Hamiltonian with microscopic control~\cite{Esslinger2010,GrossBakr2021,Bohrdt2021Review}.
However, stripe and superconducting correlations are expected only at $T/t\lesssim0.1$~\cite{Maier2005dSC,Huang2018Stripes,Wietek2021Stripes,Xiao2023Stripes}, well below what standard preparation schemes reach.
Therefore, reaching such low temperatures has long been recognised as a central challenge in the field~\cite{McKayDeMarco2011}.

Unlike solid-state experiments, cold-atom simulators are effectively isolated. 
When technical heating is well controlled, they conserve entropy rather than temperature.
The temperature reached at a given point in parameter space is therefore dictated by the entropy landscape of the Hubbard model itself, and a parameter that redistributes entropy can act as a refrigerant.
In the Hubbard context, this idea has been exploited at or near half filling through the Pomeranchuk effect~\cite{Pomeranchuk1950,Richardson1997He3}.
It utilises the spin entropy carried by localised moments, and tuning the interaction lets the spins absorb entropy from the remaining degrees of freedom~\cite{Werner2005Adiabatic,Paiva2010Isentropes,Cai2013Pomeranchuk,Taie2012,Pasqualetti2024SUN}.
Complementary strategies lower the initial entropy of state preparation, either by redistributing it into reservoirs~\cite{Bernier2009,HoZhou2009,Chiu2018StateEngineering} or by adiabatically converting a low-entropy band insulator~\cite{Lubasch2011}.
The latter approach recently brought a doped Hubbard simulator into the cryogenic regime~\cite{Xu2025Cryogenic}.
A fundamental question, however, remains open: given an initial entropy, how can one predict the temperature reachable versus doping, and how can this be used to optimise state preparation?

Addressing this requires knowledge of the entropy landscape $s(T,\delta)$ in the low-temperature doped regime, which is fundamentally different from half filling.
The intertwined spin and charge fluctuations can both accommodate entropy, and the Pomeranchuk picture of localised moments may no longer apply.
Previous calculations reported an entropy maximum at finite doping~\cite{Khatami2011Thermo,Lenihan2021Entropy,Song2026ThermalEntropy}, but they were restricted to $T/t\gtrsim 0.2$--$0.3$.
Experimental measurements were likewise restricted to $T/t\gtrsim0.6$~\cite{Cocchi2016EoS,Cocchi2017Entropy}.
These studies lie above the temperature scales relevant to stripes and superconductivity.
Consequently, no quantitative entropy map currently connects a given preparation entropy to the temperature reachable across doping in this low-temperature regime.

Here we establish this thermodynamic connection by computing the entropy landscape $s(T,\delta)$ of the square-lattice Hubbard model at $U=8t$ down to $T/t\simeq0.05$, using thermal tensor-network calculations.
At low temperatures, the entropy at half filling almost vanishes, whereas a large entropy remains upon doping.
Equivalently, at fixed entropy, a doped system is much colder than a half-filled one.
Doping thus serves not only as a state-preparation target but also as a powerful cooling resource.
This effect persists over a range of $U$ and next-nearest-neighbour hopping $t'$, a crucial tuning knob for $d$-wave superconductivity
\cite{Jiang2019Science,Qin2020NoSC,Jiang2024Hubbard6leg,Xu2024Coexistence,Jiang2026Competition}.
We point out that, for isolated quantum simulators, entropy rather than temperature is the natural axis of the phase diagram, and stripe correlations near $\delta\simeq1/8$ emerge at an entropy scale comparable to that of strong antiferromagnetic correlations at half filling.
On a \textsuperscript{6}Li quantum gas microscope, we verify the isentropic picture of isolated systems:
Spin correlations measured as a function of doping follow a line of common entropy per particle rather than a common temperature.
Finally, we combine the landscape with particle-number and entropy conservation into a design protocol, and experimentally implement a system--reservoir configuration that reaches $T/t\approx0.1$ around $\delta\simeq 1/8$.

\section{Entropy landscape and isentropic cooling}

\begin{figure*}[btp]
\includegraphics[width=1\linewidth]{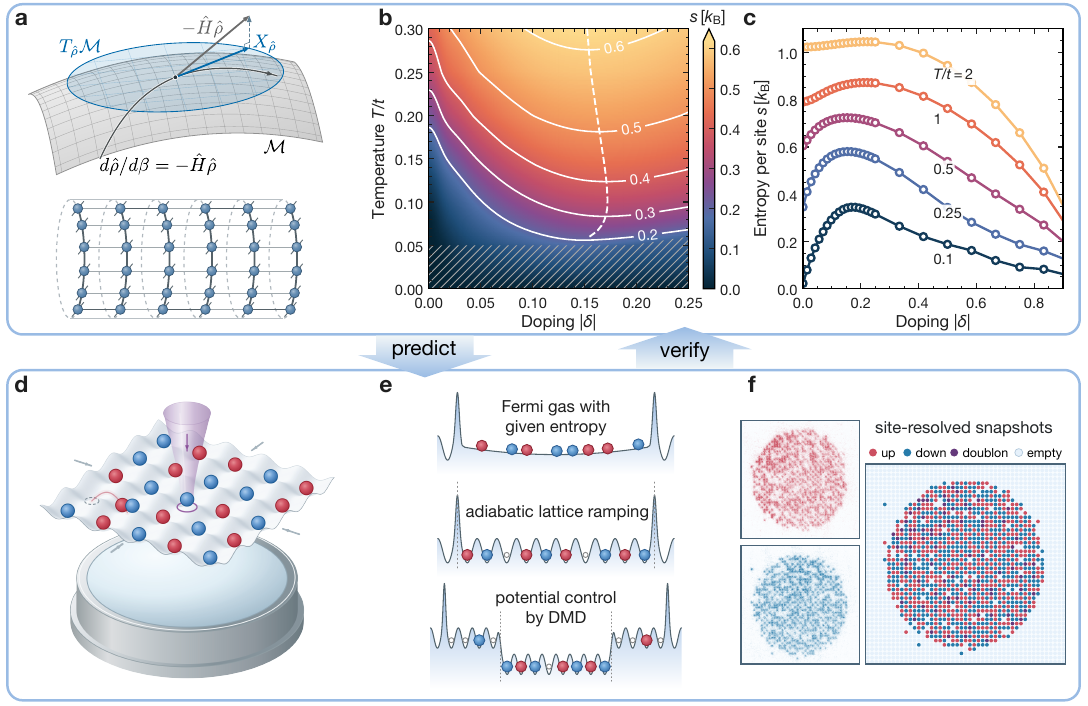}
\caption{\textbf{Entropy landscape and quantum simulation platform for the doped Fermi--Hubbard model.}
\textbf{a}, Schematic of tanTRG evolution in the matrix-product-operator manifold (top) and the cylinder geometry (bottom).
\textbf{b}, Entropy per lattice site $s(T,\delta)$ as a function of temperature $T$ and doping $\delta$.
Solid white lines are isentropes, and the white dashed line marks the doping of maximal entropy at each temperature.
The hatched region marks the lowest temperature for accurate entropy data,
below which they are extrapolated linearly to zero at $T=0$.
\textbf{c}, Entropy as a function of doping $\delta$ for various temperatures $T$, showing an increasingly sharp dip at half filling as $T$ decreases.
\textbf{d}, \textsuperscript{6}Li quantum gas microscope:
a balanced mixture of the two lowest hyperfine states, $\ket{\uparrow}$ (red) and $\ket{\downarrow}$ (blue), is loaded into a two-dimensional square optical lattice and imaged through a high-resolution objective.
\textbf{e}, State preparation: starting from a 2D Fermi gas with given entropy, the square lattice is ramped up adiabatically, and the local potential is controlled by DMD.
\textbf{f}, Site-resolved snapshots resolving singly occupied sites $\ket{\uparrow}$, $\ket{\downarrow}$ and doublons $\ket{\uparrow,\downarrow}$ generated by the microscope.
The theoretical entropy landscape predicts the cooling by isentropic doping for the Hubbard simulator, and experimental measurements in turn verify the isentropic picture.
}
\label{Fig:SContour}
\end{figure*}

\begin{figure*}[tbp]
\includegraphics[width=0.85\linewidth]{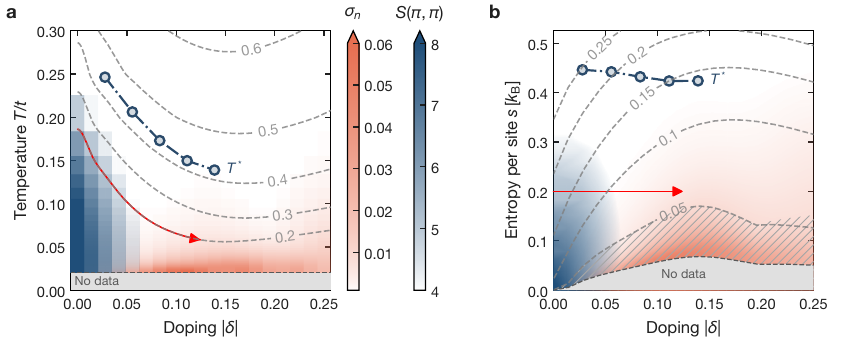}
\caption{\textbf{Temperature--doping and entropy--doping phase diagrams.}
\textbf{a}, Temperature--doping phase diagram with the isentropes of Fig.~\ref{Fig:SContour}b as dashed lines.
The entropy is averaged over periodic and antiperiodic transverse boundary conditions.
The blue colour map shows the antiferromagnetic spin structure factor $S(\pi,\pi)$, the red colour map shows the spatial standard deviation $\sigma_n$ of the charge density, which marks the stripe correlation regime.
Circles with a dash-dotted line denote the pseudogap crossover temperature $T^*$.
The spin and charge observables and the susceptibility used to extract $T^*$ are from the periodic cylinder.
The red arrow marks adiabatic cooling along the isentrope $s=0.2\,k_\mathrm{B}$ from half filling to $|\delta|\simeq 1/8$.
\textbf{b}, Entropy--doping phase diagram, obtained from panel \textbf{a} and Fig.~\ref{Fig:SContour}b by replacing the vertical axis with $s$.
Dashed lines are isotherms, the horizontal red line is the cooling process of \textbf{a}, and the circles mark the entropy values of $T^*$.
Diagonal hatching in panel \textbf{b} marks the region below the doping-dependent entropy accuracy limit of Fig.~\ref{Fig:SContour}b, where the entropy is extrapolated linearly to zero at $T=0$.
The grey band in panel \textbf{a} lies below the lowest temperature of the observable grid ($T/t=0.02$).
In panel \textbf{b}, the same no-data region lies below $s(T/t=0.02,\delta)$.
}
\label{Fig:PhaseDiagrams}
\end{figure*}

The Fermi-Hubbard Hamiltonian is given by~\cite{Hubbard1963}
\begin{equation}
  H = -t\sum_{\langle i,j \rangle, \sigma} (\hat{c}_{i\sigma}^\dag \hat{c}_{j\sigma} + \text{H.c.}) + U\sum_{i} \hat{n}_{i\uparrow} \hat{n}_{i\downarrow},
\label{Eq:Ham}
\end{equation}
where $\langle i,j \rangle$ denotes a pair of nearest-neighbour sites on the square lattice.
We compute the finite-temperature properties of this model using the tangent-space tensor renormalisation group (Fig.~\ref{Fig:SContour}a)~\cite{Li2023tanTRG,Li2026FixedFilling}.
Details of the thermal tensor-network calculations, including the computation of the thermal entropy, are given in Supplementary Sec.~\ref{SecS:TTN}.
We focus on the strong-coupling regime, $U=8t$ with nearest-neighbour hopping only; other values of $U$ and a next-nearest-neighbour hopping $t'$ are compared in Supplementary Fig.~\ref{FigS:Genericity}.
We mainly consider $L_y\times L_x=6\times12$ cylinders with open boundaries along $x$,
and average the entropy results of the periodic and antiperiodic boundary conditions along $y$.
We also perform calculations for other geometries and compare them in Supplementary Sec.~\ref{SecS:MoreData},
showing that the main results are not geometry-specific.

We first evaluate the thermal entropy per lattice site, $s(T,\delta)=S(T,\delta)/(L_xL_y)$, as a function of temperature $T$ and doping $\delta$.
Fig.~\ref{Fig:SContour}b shows the entropy landscape as a colour-scale plot.
Fig.~\ref{Fig:SContour}c shows $s$ as a function of doping for various fixed temperatures,
corresponding to horizontal cuts through the entropy landscape.
Figure~\ref{Fig:SContour}c covers wider ranges of doping and temperature.
At each fixed temperature, the entropy-versus-doping curve in Fig.~\ref{Fig:SContour}c has a dome-like shape and reaches a maximum at finite doping.
The white dashed line in Fig.~\ref{Fig:SContour}b tracks the doping at which this maximum occurs as the temperature varies.
It remains within $0.1\lesssim\delta\lesssim 0.2$ down to $T/t\simeq 0.05$, the lowest temperature for which the entropy data are accurate.
Notably, as $T$ decreases, $s(T,\delta=0)$ vanishes quickly, while the increase in $s$ upon doping away from half filling becomes increasingly sharp.
For example, along the $T/t=0.1$ curve in Fig.~\ref{Fig:SContour}c, almost no entropy remains at $\delta=0$, whereas a significant entropy of $s\simeq 0.35\,k_\mathrm{B}$ remains at $\delta\simeq 0.15$.
The sharp increase in entropy upon doping at low temperatures is also evident in the vertical cuts through the entropy landscape presented in Supplementary Fig.~\ref{FigS:SCurves}.
The finite-doping entropy maximum agrees with previous Quantum Monte Carlo results~\cite{Lenihan2021Entropy,Song2026ThermalEntropy},
but our calculations reveal its persistence to much lower temperatures.
More importantly, our calculations uncover the sharp contrast between half-filled and doped systems at low temperatures,
which gives rise to the steep isentropes and associated cooling mechanism discussed below.

A heuristic picture for this sharp contrast is the different energy scales of the underlying low-temperature states.
At half filling, charge fluctuations are frozen out by the Mott gap,
and superexchange correlations gradually quench the spin entropy at $T \lesssim J$,
where $J$ denotes the superexchange coupling.
Upon doping, charge fluctuations associated with the different spatial configurations of the dopants re-emerge,
giving rise to states with energy scales much lower than $J$ that
can effectively accommodate entropy even at very low temperatures.

As a consequence of the maximum in $s$, the constant-entropy contours (isentropes) in Fig.~\ref{Fig:SContour}b
are U-shaped.
Along each isentrope the temperature decreases rapidly upon doping away from half filling,
passes through a minimum, and then rises gradually at higher doping.
Along an isentrope, we have the thermodynamic relation
$dT/d\delta |_s=-(\partial s/\partial\delta)_T/(\partial s/\partial T)_\delta$.
Therefore, the minimum of an isentrope, where $dT/d\delta |_s=0$, coincides exactly with
the entropy maximum, where $(\partial s/\partial\delta)_T=0$ at fixed temperature $T$.
The isentrope minima thus also trace the white dashed line in Fig.~\ref{Fig:SContour}b.
Interestingly, the doping range $0.1\lesssim |\delta| \lesssim 0.2$ traced by the white dashed line is the region most relevant to stripe order and superconductivity~\cite{Zheng2017Stripes,Xu2024Coexistence}.
At very large doping values, the temperature along an isentrope rises again as expected for a dilute weakly interacting Fermi gas (Supplementary Fig.~\ref{FigS:SComparison}).

In general, a steep decrease in temperature along an isentrope enables cooling through adiabatic control of the tuning parameter.
A well-known example is adiabatic demagnetisation cooling, which exploits the magnetocaloric effect~\cite{Gschneidner2000MCE}.
In our case, the sharp, U-shaped isentropes in Fig.~\ref{Fig:SContour}b suggest cooling protocols controlled by doping.
The simplest protocol is to dope the system adiabatically along an isentrope.
For example, along the isentrope $s=0.2\,k_\mathrm{B}$, doping cools
the system from $T/t\simeq 0.19$ at half filling to $T/t\simeq 0.06$ at $|\delta| \simeq 1/8$.
This takes the system from a temperature accessible in many cold-atom experiments into the
cryogenic regime $T/t\lesssim 0.1$~\cite{Xu2025Cryogenic}, where phenomena such as stripe order and superconductivity are expected to emerge.

To illustrate how this cooling can facilitate the exploration of Hubbard-model physics, Fig.~\ref{Fig:PhaseDiagrams}a shows the temperature--doping phase diagram obtained from our calculations.
It shows both antiferromagnetic (AFM) spin fluctuations (blue) and charge stripe correlations (red), which we discuss in turn.

To explore spin correlations, we compute the spin structure factor
\begin{equation}
S(\mathbf{k}) = \frac{1}{L}\sum_{i,j} e^{\mathrm{i} \mathbf{k}\cdot
(\mathbf{r}_i-\mathbf{r}_j)} \langle \hat{\mathbf{S}}_i\cdot \hat{\mathbf{S}}_j \rangle,
\end{equation}
where $L=L_x L_y$ is the total number of sites.
$S(\pi,\pi)$ at the antiferromagnetic wavevector is shown as the blue colour map in Fig.~\ref{Fig:PhaseDiagrams}a.
Since long-range AFM order is forbidden at finite temperature in two dimensions~\cite{MerminWagner1966}, there is no sharp boundary for the AFM-correlation regime.
To highlight strong AFM correlations, we set the lower bound of the blue colour scale to a threshold
$S(\pi,\pi;T_\textrm{AFM},\delta=0)$ determined by the half-filled crossover temperature
$T_\textrm{AFM}/t\simeq0.22$ at which the specific heat peaks for
$U=8t$~\cite{Duffy1997SpecificHeat,Paiva2001Signatures,Li2023tanTRG}.
By this operational criterion, the blue colour map in Fig.~\ref{Fig:PhaseDiagrams}a identifies a regime of strong AFM correlations that shrinks rapidly with increasing doping.

To explore charge order, we compute the real-space charge distribution
$\langle \hat{n}_i \rangle = \langle \hat{n}_{i\uparrow} + \hat{n}_{i\downarrow} \rangle$.
In the cylindrical geometry, we observe charge-density modulations along the cylinder at sufficiently low temperatures (Supplementary Fig.~\ref{FigS:nx}),
signalling the expected stripe order~\cite{Zheng2017Stripes}.
To quantify the emergent charge ordering, we consider the spatial standard deviation,
\begin{equation}
\sigma_n = \sqrt{\frac{1}{L}\sum_i (\langle \hat{n}_i \rangle - n)^2},
\end{equation}
where $n$ is the overall average charge density; boundary sites are excluded from both averages (Supplementary Sec.~\ref{SecS:MoreData}).
$\sigma_n$ reflects the amplitude of charge modulation in real space~\cite{Jiang2026Competition}.
Fig.~\ref{Fig:PhaseDiagrams}a shows $\sigma_n$ as a red colour map, revealing a dome-shaped stripe correlation regime near $\delta=1/8$ within the cryogenic regime.
Since the cylinder's open boundaries pin the modulation, $\sigma_n$ indicates growing stripe correlations, not necessarily long-range order.

Above the AFM and stripe correlation regimes, we find a pseudogap regime in which the magnetic susceptibility $\chi_\textrm{m}$ is suppressed as $T$ is lowered (Supplementary Fig.~\ref{FigS:Chi}); its upper boundary, the peak temperature $T^*$ of $\chi_\textrm{m}$, decreases with doping (circles in Fig.~\ref{Fig:PhaseDiagrams}a).
The cooling path along $s=0.2\,k_\mathrm{B}$ (red arrow in Fig.~\ref{Fig:PhaseDiagrams}a) ends at the upper edge of the stripe correlation regime, which has only recently come within reach of Hubbard simulators~\cite{Xu2025Cryogenic}.

For isolated quantum simulators, entropy is conserved during state preparation and is thus a more natural thermodynamic coordinate than temperature.
Motivated by this observation, in Fig.~\ref{Fig:PhaseDiagrams}b we replot the phase diagram with $s$ replacing $T$ on the vertical axis.
The isentropic cooling trajectory then becomes a horizontal line.
The vertical extent of the stripe correlation regime (red) becomes comparable to that of the AFM-correlation regime (blue),
and the pseudogap boundary $T^*$ (circles) becomes nearly flat as well.
Preparing sufficiently low-entropy states remains an experimental challenge for Hubbard quantum simulators~\cite{McKayDeMarco2011,Xu2025Cryogenic}.
Remarkably, despite emerging at a much lower temperature, the stripe correlation regime does not require substantially lower entropy than is needed to establish strong AFM correlations.

The entropy dome, and hence the isentropic cooling, is not specific to $U=8t$ or to nearest-neighbour hopping.
For interaction strengths from $U=4t$ to $10t$, doping to $\delta=1/8$ substantially increases the entropy at fixed low temperature, and the enhancement grows with $U$, so the mechanism is most effective at strong coupling (Supplementary Fig.~\ref{FigS:Genericity}a).
Adding a next-nearest-neighbour hopping $t'=\pm0.2t$ at $U=8t$ leaves the curves of $s(T)$ at 1/8 hole doping well above the half-filled reference, with $t'<0$ giving a modest further enhancement (Supplementary Fig.~\ref{FigS:Genericity}b).
Since numerical studies have identified $d$-wave superconductivity in the $t$--$t'$ model~\cite{Jiang2019Science,Jiang2024Hubbard6leg,Xu2024Coexistence}, the same protocol offers a route into that regime.

\section{Thermodynamic design and experimental verification}

We now turn the entropy landscape into a design protocol for state preparation, first for an isolated system and then for a system coupled to an entropy-absorbing reservoir, and in each case test it against experiment.

As illustrated in Fig.~\ref{Fig:SContour}e, our experiments start with a balanced mixture of the two lowest hyperfine states of \textsuperscript{6}Li, labelled $\ket{\uparrow}$ and $\ket{\downarrow}$, cooled in a harmonic trap within a single plane of a vertical optical lattice (2D Fermi gas stage) and then loaded into a two-dimensional square lattice with spacing $a=\SI{752}{nm}$ (Hubbard stage)~\cite{FermiQP2026}.
The local chemical potential is engineered with a digital micromirror device (DMD), producing a homogeneous system in the central region of the cloud, either isolated by a potential wall (Fig.~\ref{Fig:SysIso}a), or surrounded by a reservoir of tunable filling (Fig.~\ref{Fig:SysRes}a).
The target doping $\delta$ is set by adjusting the total atom number or the reservoir potential.
The on-site interaction and the mean tunnelling are set to $U/h\simeq\SI{4.8}{kHz}$ and $t/h \simeq \SI{600}{Hz}$, such that $U/t\simeq 8$.

After equilibration, we pin the atoms \textit{in situ} and read out spin and charge with single-site resolution~\cite{FermiQP2026}.
Throughout, we characterise the spin state by the nearest-neighbour spin correlator
\begin{equation}
C^{zz}(d) = 4\left( \langle \hat{S}^z_i \hat{S}^z_j \rangle - \langle \hat{S}^z_i \rangle \langle \hat{S}^z_j \rangle \right),
\quad \abs{\mathbf{r}_i-\mathbf{r}_j}=d,
\label{Eq:Czz}
\end{equation}
evaluated at $d=1$ and averaged over the two lattice directions in the central $12\times12$ sites.

\subsection{Isolated system: isentropic doping}

\begin{figure}[!htbp]
\includegraphics[width=1\linewidth]{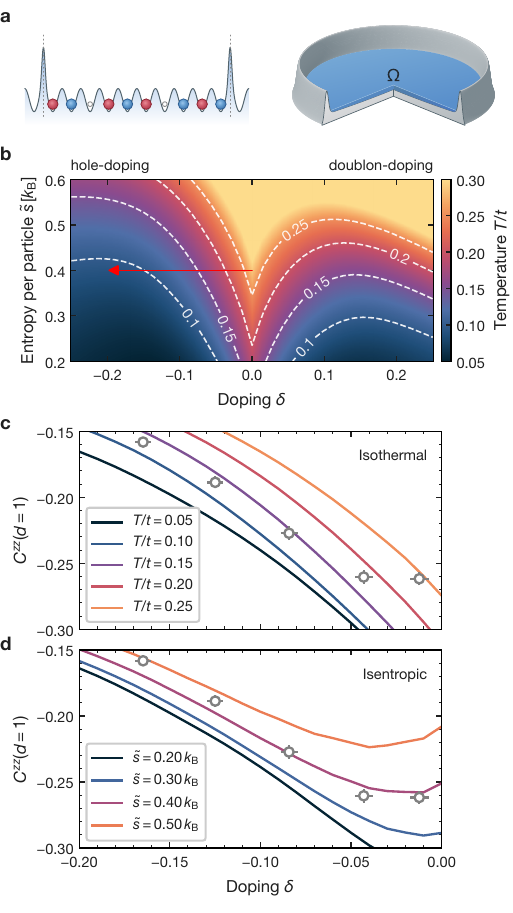}
\caption{\textbf{Thermodynamic prediction and experimental test for an isolated homogeneous system.}
\textbf{a}, Homogeneous system of area $\Omega$ on the square lattice, bounded by repulsive walls (dotted lines).
Cut through the lattice potential (left) and three-dimensional view of the confining potential with the atom cloud in blue (right).
\textbf{b}, Accessible temperature $T/t$ (colour scale) of the prepared Fermi-Hubbard system as a function of target doping $\delta$ and initial entropy per particle $\tilde{s}$.
Negative $\delta$ denotes hole doping and positive $\delta$ doublon doping.
The red arrow traces isentropic cooling at $\tilde{s}=0.4\,k_\mathrm{B}$ from half filling to $\delta=-0.2$.
\textbf{c}, \textbf{d}, Nearest-neighbour spin correlation $C^{zz}(d=1)$ versus hole doping (same data in both panels), compared with theoretical predictions at fixed $T/t$ (\textbf{c}) and fixed $\tilde{s}$ (\textbf{d}).
Error bars: s.e.m.\ (vertical) and systematic doping uncertainty (horizontal).
}
\label{Fig:SysIso}
\end{figure}

We first consider the simplest case, an isolated homogeneous Fermi-Hubbard system.
When the lattice parameters are ramped slowly compared with the intrinsic relaxation rates, the entropy is conserved up to experimental imperfections~\cite{McKayDeMarco2011}, and the final temperature follows from the isentropes of $s(T,\delta)$~\cite{Werner2005Adiabatic,Paiva2010Isentropes,Khatami2011Thermo}.
Since each preparation fixes the atom number rather than the site number, the natural experimental variable is the entropy per particle $\tilde{s}$, related to the entropy per site by $\tilde{s}=s/n$ for a homogeneous system at filling $n=1+\delta$.
Fig.~\ref{Fig:SysIso}b maps the predicted temperature $T/t$ as a function of target doping and $\tilde{s}$; at fixed $\tilde{s}$ the temperature drops steeply with doping, as the isentropes of Fig.~\ref{Fig:SContour}b imply.
The map is not particle-hole symmetric: doublon doping ($\delta>0$) requires more atoms and therefore carries a larger total initial entropy, so at fixed $\tilde{s}$ it yields a slightly hotter system than hole doping ($\delta<0$) at the same $\abs{\delta}$
(Supplementary Fig.~\ref{FigS:SperParticle}).

To test this prediction, we measure $C^{zz}(d=1)$ over a range of dopings by varying the atom number in the 2D Fermi gas stage, restricting ourselves here to the hole-doping side.
Compared with isotherms of $C^{zz}(d=1)$ versus $\delta$ (Fig.~\ref{Fig:SysIso}c), no single temperature describes the data over the full doping range: the measured correlations indicate cooling from $T/t \approx 0.24$ near half filling to $T/t \approx 0.13$ at $\delta \approx -0.16$.
Instead, the data broadly follow the isentropic curve at $\tilde{s}\approx0.4\,k_\mathrm{B}$ (Fig.~\ref{Fig:SysIso}d), along which the predicted temperature drops from $T/t \approx 0.25$ near half filling to $\approx 0.10$ for $\abs{\delta} \gtrsim 0.15$ (red arrow in Fig.~\ref{Fig:SysIso}b), with a slight upward drift in $\tilde{s}$ at larger doping likely reflecting the weak dependence of the initial entropy on the evaporation trap depth used to tune the atom number~\cite{Lous2017} (Supplementary Sec.~\ref{SecS:Sequence}).

\subsection{System--reservoir setup: entropy bath}

\begin{figure*}[tbp]
\includegraphics[width=1\linewidth]{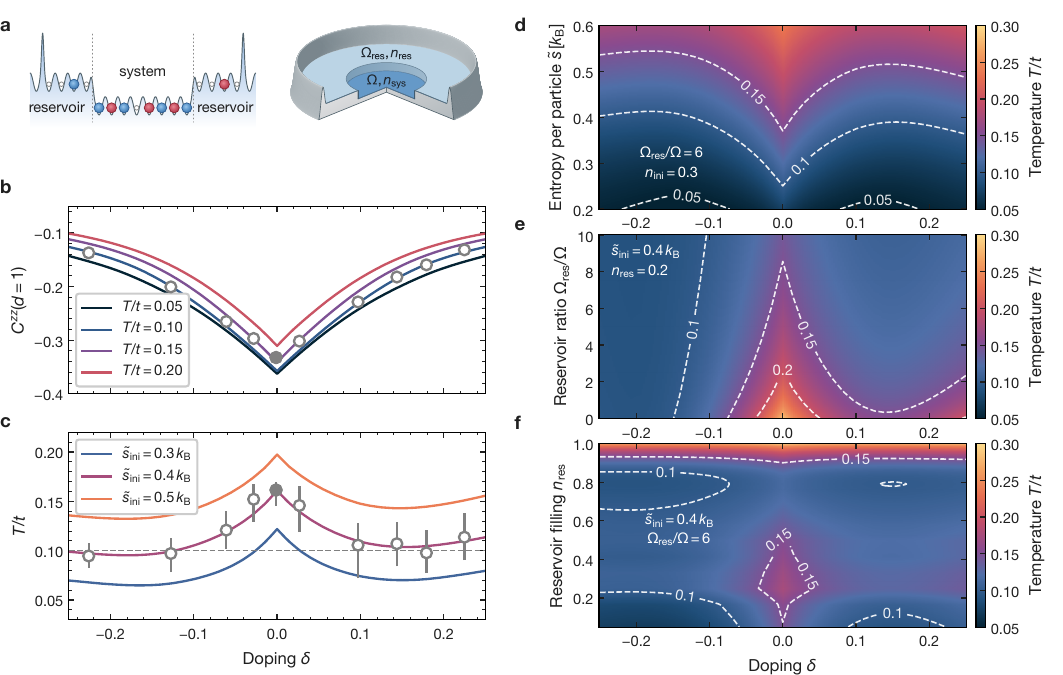}
\caption{\textbf{Thermodynamic design and experimental test in a system--reservoir setup.}
\textbf{a}, System--reservoir geometry.
By varying the local potentials, a central system of area $\Omega$ and filling $n_\textrm{sys}$ held at the target doping is coupled to a reservoir of area $\Omega_\textrm{res}$ and filling $n_\textrm{res}$ that acts as a particle and entropy bath.
\textbf{b}, Nearest-neighbour spin correlation $C^{zz}(d=1)$ versus doping $\delta$.
Lines: theoretical predictions at fixed $T/t$; points: experimental data.
Points with $\delta\gtrsim0.1$ come from a second scan with the same geometry; the filled circle is the half-filling data of Supplementary Fig.~\ref{FigS:LongRange}.
\textbf{c}, Temperatures obtained from \textbf{b} (points) and predictions for $\tilde{s}_\textrm{ini}=0.3,\,0.4,\,0.5\,k_\mathrm{B}$ at $\Omega_\textrm{res}/\Omega=6$ and initial global filling $n_\textrm{ini}=0.3$ (lines).
The dashed line marks $T/t=0.1$.
\textbf{d}--\textbf{f}, Achievable system temperature $T/t$ (colour scale) as a function of doping $\delta$ and one of three preparation parameters (with the other two held fixed),
namely initial entropy per particle $\tilde{s}$ (\textbf{d}), reservoir-to-system area ratio $\Omega_\textrm{res}/\Omega$ (\textbf{e}) and reservoir filling $n_\textrm{res}$ (\textbf{f}).
Panel \textbf{d} fixes $\Omega_\textrm{res}/\Omega=6$ and initial global filling $n_\textrm{ini}=0.3$;
panel \textbf{e} fixes $\tilde{s}_\textrm{ini}=0.4\,k_\mathrm{B}$ and $n_\textrm{res}=0.2$;
panel \textbf{f} fixes $\tilde{s}_\textrm{ini}=0.4\,k_\mathrm{B}$ and $\Omega_\textrm{res}/\Omega=6$.
Panel \textbf{d} is the system--reservoir counterpart of the isolated-system map in Fig.~\ref{Fig:SysIso}b.
Dashed contours label constant $T/t$.
Error bars in \textbf{b}: s.e.m.\ (vertical) and systematic doping uncertainty (horizontal), both propagated into \textbf{c}.
}
\label{Fig:SysRes}
\end{figure*}

The isentropic cooling can be enhanced further by coupling the system to a reservoir that acts as a particle and entropy bath~\cite{Bernier2009,HoZhou2009,Mazurenko2017,Chiu2018StateEngineering}.
Starting from the harmonically trapped 2D Fermi gas with atom number $N$ and entropy per particle $\tilde{s}_\textrm{ini}$, the DMD potential is ramped during lattice loading to form a central system of area $\Omega$ at the target doping and a surrounding reservoir of area $\Omega_\textrm{res}$ and filling $n_\textrm{res}$ (Fig.~\ref{Fig:SysRes}a).
The potential offset between the two regions controls the particle transfer, and the reservoir absorbs the excess entropy while the total entropy of system and reservoir is assumed to remain fixed.

Assuming that system and reservoir remain in equilibrium at a common temperature $T_\textrm{eq}$ but different fillings, $n_\textrm{sys}=1+\delta$ and $n_\textrm{res}=1+\delta_\textrm{res}$, particle-number and entropy conservation between the 2D Fermi gas stage and the final configuration read
\begin{eqnarray}
 & \Omega\, (1+\delta) + \Omega_\textrm{res} \, (1+\delta_\textrm{res}) = N, \label{Eq:SysRes1}\\
 & \Omega \, s (T_\textrm{eq}, \delta)+ \Omega_\textrm{res} \, s(T_\textrm{eq}, \delta_\textrm{res}) = N \tilde{s}_\textrm{ini}. \label{Eq:SysRes2}
\end{eqnarray}
With the landscape $s(T,\delta)$ (used for both system and reservoir) as input, these equations yield $T_\textrm{eq}$ at the target doping $\delta$ for any allowed set of system and reservoir parameters, and comparing configurations identifies the optimal one.

We now apply this recipe by varying one preparation parameter at a time (Fig.~\ref{Fig:SysRes}d--f).
The temperature map in Fig.~\ref{Fig:SysRes}d is the system--reservoir counterpart of the isolated-system map in Fig.~\ref{Fig:SysIso}b.
At the same target doping and $\tilde{s}_\textrm{ini}$, coupling to the reservoir makes lower temperatures accessible.
Lowering the initial entropy per particle (Fig.~\ref{Fig:SysRes}d) makes $T/t = 0.05$ achievable once $\tilde{s}_\textrm{ini}\lesssim0.23\,k_\mathrm{B}$,
somewhat more than half of the $\tilde{s}_\textrm{ini}\approx0.4\,k_\mathrm{B}$ in the isolated-system experiments above.
Increasing the reservoir area (Fig.~\ref{Fig:SysRes}e) helps, but with diminishing returns: for $\delta\approx0.15$ the temperature drops from $T/t\approx0.16$ without a reservoir to $\approx0.12$ at $\Omega_\textrm{res}/\Omega=6$ and only to $\approx0.11$ at $\Omega_\textrm{res}/\Omega=10$, because the dominant cooling comes from the entropy dome of the Hubbard model itself.

The reservoir filling is the most instructive control parameter.
The temperature map in Fig.~\ref{Fig:SysRes}f exhibits two cooling regions:
a high-filling valley centred at $n_\textrm{res}\simeq 0.8$
and a dilute region at $n_\textrm{res}\lesssim 0.2$, where the temperature keeps decreasing towards low filling.
For nearly half-filled systems ($\abs{\delta}\lesssim 0.05$), the lowest temperature is reached
in the high-filling valley, whereas for $\abs{\delta}\gtrsim0.1$ a dilute reservoir is colder.
The dilute region lies where the doping grid of the entropy landscape is coarsest, so we do not quote its optimal filling.
Relative to an isolated system, the optimised reservoir lowers the predicted temperature from $T/t\simeq0.29$ to $\simeq0.12$ at $\delta=0$, a reduction by more than a factor of two, and from $T/t\simeq0.16$ to $\lesssim0.10$ at $\delta\simeq0.15$.
Thus, our recipe can tailor the reservoir configuration to each target doping while substantially enhancing the cooling relative to an isolated system.

In the experiment, we use $\Omega_\textrm{res}/\Omega=6$, with the initial entropy per particle $\tilde{s}_\textrm{ini}\approx0.4\,k_\mathrm{B}$ determined independently in the isolated-system measurement above.
The fixed-number prediction in Fig.~\ref{Fig:SysRes}c uses $n_\textrm{ini}=0.3$ and follows $n_\textrm{res}=[(1+r)n_\textrm{ini}-(1+\delta)]/r$, where $r=\Omega_\textrm{res}/\Omega$, so that $0.14\lesssim n_\textrm{res}\lesssim0.23$ over the doping range shown.
Along this path the predicted temperature for $\tilde{s}_\textrm{ini}=0.4\,k_\mathrm{B}$ falls from $T/t\simeq0.16$ at half filling to $\simeq0.10$ near $\delta=-0.18$ and to $\simeq0.10$--$0.11$ for $0.1\lesssim\delta\lesssim0.2$.
We measure $C^{zz}(d=1)$ versus doping on both sides of half filling (circles in Fig.~\ref{Fig:SysRes}b).
The temperatures extracted from them (Fig.~\ref{Fig:SysRes}c) follow the prediction for $\tilde{s}_\textrm{ini}=0.4\,k_\mathrm{B}$ within their uncertainties: $T/t\approx0.10$ for $\delta\lesssim-0.13$ and $T/t\approx0.10$--$0.11$ for $0.1\lesssim\delta\lesssim0.22$.
The reservoir indeed cools the doped system to $T/t\approx0.1$ on both sides of half filling.

\section{Discussion and outlook}

In this work, we have mapped the entropy landscape of the doped Fermi-Hubbard model towards the ground-state regime and identified doping itself as a strong refrigerant.
Together with particle-number and entropy conservation, the landscape provides a recipe for predicting attainable temperatures and designing optimal system configurations.
Our experiments validate the cooling approach for systems in isolation and with coupling to a bath.
The cryogenic regime around $1/8$ doping, long out of reach, thus comes within reach of present-day quantum gas microscopes without additional cooling machinery: the entropy sink is supplied by the Hubbard model itself, and the protocol should therefore carry over to $t$--$t'$ lattices and even to multi-band Emery model lattices~\cite{Lange2026Emery,mccabe2026} that may host $d$-wave superconductivity.

A promising route to even lower temperatures is to reduce the initial entropy,
building on band-insulator-based adiabatic preparation schemes already realised experimentally~\cite{Chiu2018StateEngineering,Xu2025Cryogenic}.
In particular, Ref.~\cite{Xu2025Cryogenic} achieved entropies as low as $0.03\,k_\mathrm{B}$ per particle.
Our entropy landscape substantiates this cooling approach and indicates that,
provided subsequent manipulation remains close to adiabatic,
such low entropies could enable temperatures on the order of $T/t\sim10^{-2}$ for $0.1\lesssim |\delta| \lesssim0.2$, deep within the stripe-correlation regime.
Bilayer lattice splitting could implement the same band-insulator conversion protocol while allowing for arbitrary in-plane lattice geometries, and may be even more favourable for controlling heating~\cite{Lubasch2011,Koepsell2020Bilayer}.
This would push doped Fermi-Hubbard quantum simulation close to the ground-state regime.

More broadly, our results suggest a cooling strategy for analogue quantum simulators: adiabatically steer the system towards regions with an enhanced density of low-energy many-body states.
At fixed preparation entropy, the larger entropy capacity of such regions translates into lower temperatures, potentially making the most strongly correlated regimes more accessible rather than less.
The magnetocaloric effect, which peaks near magnetic phase transitions, exploits the same principle in solid-state materials~\cite{Gschneidner2000MCE}.
Candidate systems include frustrated lattices hosting quantum-spin-liquid candidates with their abundance of low-energy states~\cite{Broholm2020QSL,Xu2023Frustration}, flat-band systems with their large entropy capacity~\cite{Rozen2021TBG}, and quantum critical points, above which entropy accumulates~\cite{Zhu2003Grueneisen}.

Beyond guiding cooling protocols, the entropy axis offers a new view of the phase diagram itself.
In Fig.~\ref{Fig:PhaseDiagrams}b, the near alignment of the entropies associated with the otherwise distinct stripe, antiferromagnetic and pseudogap temperature scales raises the possibility that entropy exposes an organising principle obscured in the conventional temperature--doping phase diagram.
One intriguing possibility is that the entropy dome itself reflects quantum-critical fluctuations associated with the pseudogap.
The existence of a critical point underlying such fluctuations has long been debated in the cuprates~\cite{TallonLoram2001,ProustTaillefer2019}, where the normal-state electronic specific heat peaks sharply at the pseudogap critical doping~\cite{Michon2019QCP}.
Whether such a common origin connects the entropy anomaly, the flat $T^*$ line and the matching dome heights remains an open question.

\section{Acknowledgements}
We thank Changkai Zhang for helpful discussions.
This work was supported by the Max Planck Society (MPG), the German Federal Ministry of Research, Technology and Space (BMFTR Grant No.~13N15890, FermiQP), the Deutsche Forschungsgemeinschaft through Germany's Excellence Strategy (EXC-2111-390814868) and the Research Unit ``QUAST'' (Project ID FOR5249, Project No.~449872909), and the Horizon Europe programme HORIZON-CL4-2022-QUANTUM-02-SGA (Project No.~101113690, PASQuans2.1).
It is part of the Munich Quantum Valley, supported by the Bavarian state government with funds from the Hightech Agenda Bayern Plus.
We thank the ASC cluster for the technical support and generous allocation of CPU time.

\apptocmd{\thebibliography}{\setlength{\itemsep}{-1pt}}{}{}
\bibliography{references}

\newpage
\clearpage

\begin{center}
{\textbf{Supplementary Information}}
\end{center}

\renewcommand\thefigure{S\arabic{figure}}
\renewcommand\theequation{S\arabic{equation}}
\renewcommand\theHfigure{S\arabic{figure}}
\renewcommand\theHequation{S\arabic{equation}}
\renewcommand\thesection{S-\arabic{section}}
\renewcommand\thesubsection{\thesection.\Alph{subsection}}
\setcounter{secnumdepth}{2}

\setcounter{section}{0}
\setcounter{figure}{0}
\setcounter{equation}{0}
\setcounter{table}{0}

\section{Thermal tensor network computations}
\label{SecS:TTN}
To compute finite-temperature properties of the Hubbard model,
we employ the tangent-space tensor renormalisation group
(tanTRG, Fig.~\ref{Fig:SContour}a)~\cite{Li2023tanTRG}.
This approach represents the thermal density operator $\hat{\rho}(\beta)=\mathrm{e}^{-\beta \hat{H}}$ as a matrix product operator (MPO).
The MPO goes through all lattice sites along a proper path (e.g., the snake path illustrated in Fig.~\ref{Fig:SContour}a), effectively mapping the lattice to a quasi-1D system.
Then the Bloch equation $d\hat{\rho} /d\beta=-\hat{H}\hat{\rho}$ is solved by using the time-dependent variational principle (TDVP)~\cite{Haegeman2011,Haegeman2016}.
As illustrated in Fig.~\ref{Fig:SContour}a, the Bloch-equation direction $-\hat{H}\hat{\rho}$ is projected onto the tangent space $T_{\hat{\rho}}\mathcal{M}$ of the MPO manifold $\mathcal{M}$, yielding the optimal on-manifold evolution $X_{\hat{\rho}}$.
We also use the controlled bond expansion technique~\cite{Gleis2023CBE,Li2024CBE} to accelerate the imaginary-time evolution by TDVP.
Our algorithm works in the grand canonical ensemble, and a chemical potential term $-\mu \sum_i \hat{n}_i$ with $\hat{n}_i = \hat{n}_{i\uparrow} + \hat{n}_{i\downarrow}$ is added to the Hamiltonian.
With a recently developed technique~\cite{Li2026FixedFilling}, we adaptively tune $\mu$ to fix the expectation value of the particle number during the imaginary-time evolution.
The thermal entropy is computed by the thermodynamic relation $S=(E-F)/T$,
where $E=\langle \hat{H} \rangle$ is the total energy and
$F = -T\ln \mathrm{Tr}(\mathrm{e}^{-\beta \hat{H}})$ is the free energy.
In our tensor network code, SU(2) or U(1) symmetries in the charge or spin channels are implemented through the tensor library QSpace
\cite{Weichselbaum2012,Weichselbaum2020,Weichselbaum2024,Weichselbaum2024Code}.
For the bond dimension, we retain up to $D^*=4000$ U(1)$_\textrm{charge} \times$SU(2)$_\textrm{spin}$ multiplets,
equivalent to $D\simeq 11000$ individual states, which ensures good data convergence.
In Supplementary Sec.~\ref{SecS:ConvergeCheck} we show the convergence check separately
for different quantities, as their convergence behaviour and temperature range can differ.
To compute the magnetic susceptibility, we add a small magnetic field term
$-h\sum_i \hat{S}^z_i$ with $h=0.01$, and measure the induced magnetisation
$M = \sum_i\langle \hat{S}^z_i\rangle/L$, which yields $\chi_m = M/h$.
The magnetic field breaks the spin SU(2) symmetry, and thus the $\chi_m$ data are
computed with $D=6000$ U(1)$_\textrm{charge} \times$U(1)$_\textrm{spin}$ states.
Regarding the system geometry, we mainly consider $L_y\times L_x = 6\times 12$ cylinders with open boundaries along $x$.
For boundaries along $y$, we average the entropy data of the periodic and antiperiodic boundary conditions to alleviate finite-width effects~\cite{LeBlanc2015Benchmarks}.
We also perform computations for other geometries such as $L_y\times L_x = 4\times 24$
cylinders to ensure that the main results are not geometry-specific.
The computational results in the main text all belong to $6\times 12$ cylinders.
In Supplementary Fig.~\ref{FigS:SComparison}, we compare the entropy landscape for
$6\times 12$ and $4\times 24$ cylinders, and also for an $8\times 8$ torus computed by QMC.

\section{Quantum Monte Carlo computations}
As a complementary method, we also use Quantum Monte Carlo to compute the entropy landscape
for $8\times 8$ torus systems (periodic in both the $x$ and $y$ directions),
which is wider than the accessible width $L_y=6$ for tanTRG.
However, the sign problem limits the accessible temperature to $T/t\gtrsim 0.35$.
The resulting entropy landscape is shown in Fig.~\ref{FigS:SComparison}c,
which is qualitatively consistent with the tanTRG results.

In the determinant formulation of Quantum Monte Carlo for fermionic systems (DQMC), an interacting system in $d$ dimensions is mapped to $d+1$ dimensions via the introduction of imaginary time; the quantum fluctuations of the system appear as correlations along this imaginary time axis~\cite{blankenbecler1981monte,hirsch1983discrete}. The imaginary time axis runs from $\tau=0$ to $\tau=\beta$ (the inverse temperature) and is discretised in steps $\Delta \tau$, and the partition function $Z=\Tr e^{-\beta \hat{H}}$ is Trotterised into $Z = \Tr[ \prod_{l}e^{-\Delta \tau_l \hat{H}_{K}}e^{-\Delta \tau_{l} H_{I}}]$. Here, $\hat{H}_{K}$ refers to the part of the Hamiltonian quadratic in fermionic operators, and $\hat{H}_{I}$ refers to the part quartic in the fermionic operators. Finally, $H_{I}$ is decoupled via the introduction of auxiliary Hubbard--Stratonovich fields at spatial index $i$ and temporal index $l$, $\phi_{i,l}$, and the fermions are integrated out. The partition function can then be evaluated using Monte Carlo sampling over these auxiliary fields.

For our computations, we use a square lattice of size $8 \times 8$ with periodic boundary conditions along both $x$ and $y$ directions, simulated in the grand canonical ensemble, using the particle-hole-symmetric form of the Hubbard interaction such that half filling corresponds to $\mu = 0$.
The entropy is computed via the Maxwell relation, $\left(\partial s/\partial \mu\right)_{T} = \left(\partial n/\partial T \right)_{\mu}$, yielding $s (\mu,T) = \int_{\mu_\textrm{ref}}^{\mu}d\mu (\partial n/\partial T)_{\mu}$. 
The starting point $\mu_\textrm{ref}$ is chosen to be $\mu_\textrm{ref}=-2U$ such that the average occupancy $n = \frac{1}{N}\sum_{i\sigma}\langle \hat{c}^{\dagger}_{i\sigma}\hat{c}_{i\sigma}\rangle$ at $\mu_\textrm{ref}$ is $O(10^{-4})$ at the highest temperature $T=1$, and the reference entropy is taken to be 0.
We use $2 \times10^4$ warm-up sweeps, followed by $2\times10^5$ measurement sweeps, and $n$ is calculated within error bars of at most $10^{-4}$. For evaluating the numerical derivative, we use a $\beta$ grid of spacing $\delta \beta = 0.1$. The integral over $\mu$ and the corresponding error bars of the entropy are calculated using trapezoidal integration, with a $\mu$ grid of $\delta\mu = 0.2$. The computation of the entropy via this route shows minimal system size dependence~\cite{silva2023effects}.

\section{More supporting thermal tensor network data}
\label{SecS:MoreData}

\subsection{Entropy versus temperature}

\begin{figure}[!htbp]
\includegraphics[width=0.8\linewidth]{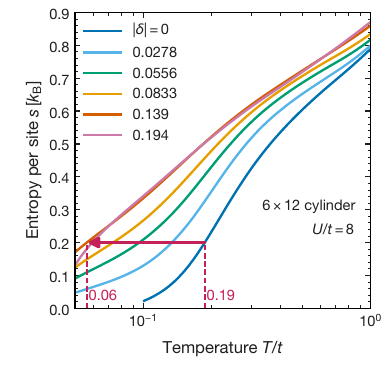}
\caption{\textbf{Vertical cuts of the entropy landscape.}
Here we show the entropy as a function of temperature $T/t$ for various doping levels $\delta$, which exhibits a steep increase upon doping from half filling.
The entropy is averaged over periodic and antiperiodic transverse boundary conditions.
The isentropic cooling process with increasing doping in Fig.~\ref{Fig:PhaseDiagrams}a is also marked here (red arrow).
}
\label{FigS:SCurves}
\end{figure}

In Fig.~\ref{Fig:SContour}b in the main text, we have shown the entropy landscape as a colour-map plot.
In Fig.~\ref{Fig:SContour}c we also provide horizontal cuts of the entropy landscape,
and we observe a sharp increase with doping followed by a dome at $0.1\lesssim\delta\lesssim0.2$.
Here in Fig.~\ref{FigS:SCurves} we display vertical cuts of the entropy landscape, i.e.,
$s$ versus $T$ for various fixed dopings. We observe that the curves overall exhibit a steep increase
upon doping from half filling, until the entropy reaches its maximum near $\delta\simeq 0.14$.
Therefore, the rich entropy upon doping is also reflected in these vertical cuts,
which supports our isentropic cooling principle.

\subsection{Genericity in \texorpdfstring{$U$ and $t'$}{U and t'}}
\label{SecS:Genericity}

\begin{figure}[!htbp]
\includegraphics[width=1\linewidth]{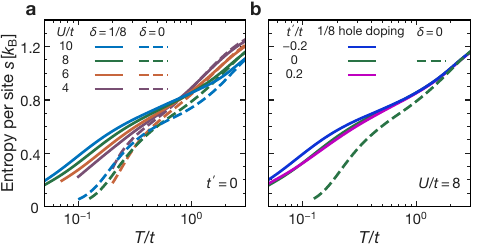}
\caption{\textbf{Genericity of isentropic cooling.}
\textbf{a}, Entropy per site $s$ versus temperature $T/t$ at half filling
(dashed lines) and at $1/8$ doping (solid lines) for $U/t=4,\,6,\,8,\,10$ and $t'=0$.
\textbf{b}, Entropy per site $s$ versus temperature $T/t$ at $1/8$ hole doping
for $U/t=8$ and $t'=0,\,\pm0.2t$.
The dashed curve shows the $t'=0$ result at half filling for reference.
The data are computed for $L_y = 6$ cylinder systems with periodic boundary conditions along $y$. }
\label{FigS:Genericity}
\end{figure}

So far, the main text has focused on $U=8t$ with nearest-neighbour hopping only.
Here we show that the entropy enhancement upon doping, and hence the resulting
isentropic cooling, persists over a broad range of interaction strengths and
in the presence of next-nearest-neighbour hopping $t'$.
The latter is included as $\hat{H}' = -t'\sum_{\langle\langle i,j \rangle\rangle, \sigma} (\hat{c}_{i\sigma}^\dag \hat{c}_{j\sigma} + \text{H.c.})$, where $\langle\langle i,j \rangle\rangle$ runs over the diagonal (next-nearest-neighbour) pairs of the square lattice.
With this sign convention, the $t'<0$ and hole-doped model corresponds to the hole-doped cuprates.
For $t'\neq0$ the model is no longer particle-hole symmetric.

Fig.~\ref{FigS:Genericity}a compares the entropy curves at half filling
and at 1/8 doping for interaction strengths from $U=4t$ to $U=10t$.
For every $U$ considered, doping to $|\delta|=1/8$ substantially increases the
entropy at fixed low temperature, with the enhancement becoming more pronounced as
$U$ increases.
Consequently, isentropic doping will lower the temperature throughout this range
of interactions and be particularly effective at strong coupling.

Fig.~\ref{FigS:Genericity}b tests the effect of next-nearest-neighbour
hopping at fixed $U=8t$ and 1/8 hole doping.
The curves for $t'=0$ and $t'=0.2t$ are nearly indistinguishable, whereas
$t'=-0.2t$ produces a modest further increase in entropy.
At low temperature, all three doped curves remain well above the half-filled $t'=0$ reference.
At strong coupling and half filling, the leading effect of $t'$ arises through
the next-nearest-neighbour superexchange $J'=4t'^2/U$ and is therefore small
for the values considered here.
Thus, moderate next-nearest-neighbour hopping does not alter the cooling
mechanism.
Numerical studies have identified $d$-wave superconductivity in this extended
model~\cite{Jiang2019Science,Jiang2024Hubbard6leg,Xu2024Coexistence}.
Our cooling protocols therefore offer a route towards this
regime in future quantum simulations of the $t$--$t'$ Hubbard model.

\subsection{Consistency of the entropy results across different computational settings}

\begin{figure*}[bthp]
\includegraphics[width=1\linewidth]{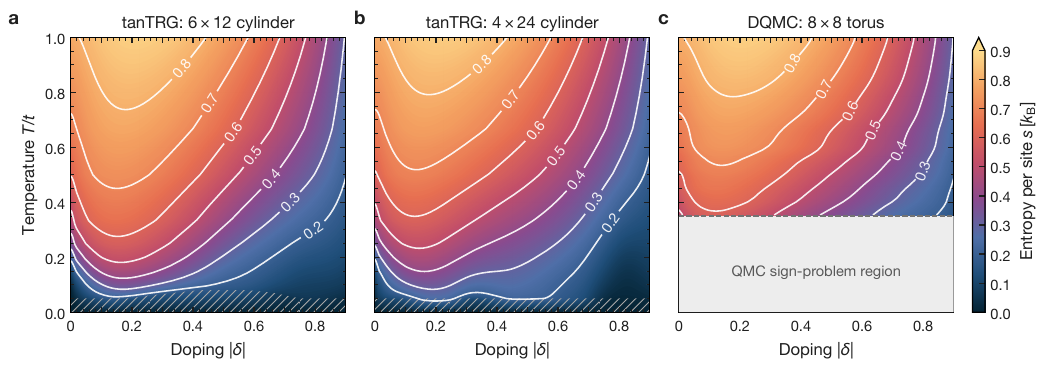}
\caption{\textbf{Comparison of entropy landscapes computed using different settings.}
\textbf{a} and \textbf{b}, Entropy landscape $s(T,\delta)$ computed by tanTRG
for $6\times 12$ and $4\times 24$ cylinders, respectively.
Panel \textbf{a} averages the results for periodic and antiperiodic transverse boundary conditions,
and panel \textbf{b} only shows the periodic-boundary result.
The hatched regions mark the lowest temperature for accurate entropy data,
below which they are extrapolated linearly to zero at $T=0$.
The accuracy-limit temperature depends on doping in panel \textbf{a} and is $T/t=0.05$ in panel \textbf{b}.
\textbf{c}, QMC results for an $8\times 8$ torus,
which are limited to $T/t\geq 0.35$ by the sign problem.
}
\label{FigS:SComparison}
\end{figure*}

The entropy landscape shown in Fig.~\ref{Fig:SContour}b of the main text was computed for a $6\times 12$ cylinder.
To assess the dependence on geometry, we also performed tanTRG calculations for $4\times 24$ cylinders.
As a complementary approach, we used QMC to study an $8\times 8$ torus
(periodic in both the $x$ and $y$ directions), whose width exceeds the maximum width $L_y=6$ accessible to tanTRG.
However, because the sign problem becomes increasingly severe at low temperatures,
the QMC calculations can only reach $T/t\simeq 0.35$.
Figure~\ref{FigS:SComparison} compares the entropy landscapes obtained for the three geometries.
The figure displays wider doping and temperature ranges, $0\leq |\delta|\leq 0.9$ and
$0\leq T/t\leq 1$, than Fig.~\ref{Fig:SContour}b.
The landscapes for the different geometries are qualitatively consistent:
each exhibits a ridge within $0.1\lesssim |\delta|\lesssim 0.2$ that extends
from the high-temperature regime at $T/t=1$ down to $T/t\simeq 0.05$.
Accordingly, the contours, i.e., the isentropes, all have valley-like shapes,
with minima at dopings within $0.1\lesssim |\delta|\lesssim 0.2$.
These results demonstrate that the key feature of the entropy landscape is intrinsic
to the 2D Hubbard model rather than dependent on the specific geometry used.

\subsection{Magnetic susceptibility}

\begin{figure}[!htbp]
\includegraphics[width=0.9\linewidth]{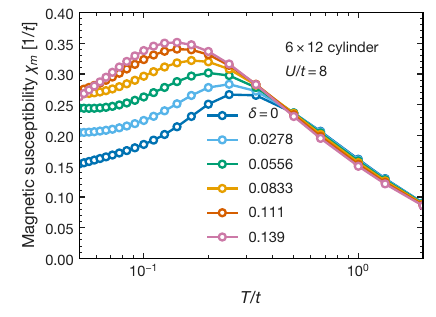}
\caption{\textbf{Magnetic susceptibility.}
$\chi_\textrm{m}$ as a function of temperature $T/t$ for different doping levels.
Here we show the data computed for $6\times 12$ cylinder systems with $U/t=8$ and periodic boundary condition along $y$.
The position of each maximum defines $T^*(\delta)$ as a function of doping.
}
\label{FigS:Chi}
\end{figure}

In Fig.~\ref{Fig:PhaseDiagrams}a in the main text, we have shown the
pseudogap temperature $T^*$ versus doping, which is determined by finding
the maximum position of the magnetic susceptibility $\chi_\textrm{m}$.
Here in Fig.~\ref{FigS:Chi} we present $\chi_\textrm{m}$ as a function of $T/t$ for various dopings.
The $\chi_\textrm{m}$ data are for $6\times 12$ cylinder systems with $U/t=8$,
and bond dimensions of up to $D=6000$ U(1)$_\textrm{charge} \times$U(1)$_\textrm{spin}$ states are retained in the computations.
We observe that all $\chi_\textrm{m}$ curves exhibit a maximum at a doping-dependent temperature $T^*(\delta)$,
below which $\chi_\textrm{m}$ decreases as $T$ is lowered.
Upon increasing doping from half filling, the maximum value of $\chi_\textrm{m}$ increases and its position, $T^*$, is pushed towards lower temperatures.
This gives rise to the decreasing $T^*$ with increasing doping shown in Fig.~\ref{Fig:PhaseDiagrams}a using a dash-dotted blue line.

\subsection{Charge density modulations}

\begin{figure}[!htbp]
\includegraphics[width=1\linewidth]{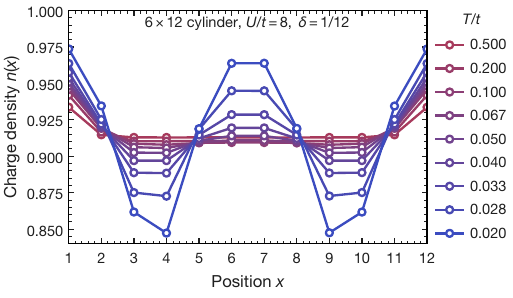}
\caption{\textbf{Spatial charge density.}
Charge density $n(x)$ as a function of the longitudinal position $x$ on a $6\times 12$
cylinder with periodic boundary condition along $y$ at 1/12 hole doping for various temperatures.
Prominent charge-density modulations are observed in the bulk for $T/t\lesssim 0.05$.
}
\label{FigS:nx}
\end{figure}

In Fig.~\ref{Fig:PhaseDiagrams}a of the main text, we show
the spatial standard deviation $\sigma_n$ of the charge density.
Here, we present the corresponding spatial charge-density profile.
Our calculations employ a cylindrical geometry that is periodic along the $y$ direction
and has open boundaries at $x=1$ and $x=L_x$.
When evaluating $\sigma_n$ for Fig.~\ref{Fig:PhaseDiagrams}a, we exclude the sites
$x=1,2,L_x-1,L_x$ to mitigate boundary effects, and $L$ and $n$ are correspondingly
replaced by their bulk values.
In this geometry, the real-space charge density can exhibit modulations along $x$
while remaining uniform along $y$ up to numerical accuracy.
As an example, Fig.~\ref{FigS:nx} shows the longitudinal charge distribution $n(x)$
on a $6\times 12$ cylinder at $|\delta|=1/12$ hole doping for several temperatures.
As $T$ decreases, a modulation gradually emerges and becomes prominent in the bulk
for $T/t\lesssim 0.05$, within the cryogenic regime.

\section{Convergence checks for the thermal tensor network data}
\label{SecS:ConvergeCheck}

In this section, we present convergence checks for our thermal tensor network data.
Since different quantities may exhibit different convergence behaviour with bond dimension,
we discuss each quantity separately.

\subsection{Entropy}

\begin{figure}[H]
\includegraphics[width=0.9\linewidth]{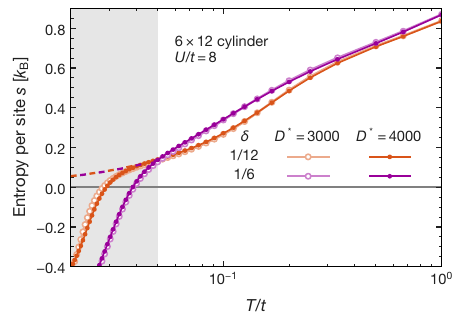}
\caption{\textbf{Convergence and accuracy limit of the entropy.}
The entropy per site for a $L_y\times L_x=6\times 12$ cylinder with periodic boundary condition along $y$ is shown as a function of temperature at dopings $\delta=1/12$ and $1/6$.
The circles are raw data points and the solid lines are guides for the eye.
Results obtained with bond dimensions $D^*=3000$ and $4000$ are compared.
The grey-shaded region at $T/t<0.05$ indicates the regime in which the entropy data become inaccurate.
The dashed curves show the linear extrapolations in $T$ from the $D^*=4000$ data at $T/t=0.05$ to $s=0$ at $T=0$, illustrating the procedure used in the hatched region of Fig.~\ref{Fig:SContour}b.
They are not straight lines here as the $T$-axis is in logarithmic scale.
}
\label{FigS:SConverge}
\end{figure}

Here we examine the convergence of the entropy data and
explain how we determine the temperature limit of their accuracy.
Fig.~\ref{FigS:SConverge} shows the entropy as a function of temperature
for a $6\times 12$ cylinder at dopings $\delta=1/12$ and $1/6$.
Results computed with bond dimensions $D^*=3000$ and $4000$ are compared.
As $T$ decreases, all curves exhibit a downturn below a certain temperature.
Below this point, the entropy drops rapidly with decreasing $T$ and can even become negative.
The results for different bond dimensions coincide well above the downturn,
but differ slightly below it.
We find that this downturn in the entropy curve is ubiquitous
in our tanTRG calculations and may reflect an inherent limitation of the tanTRG algorithm.
The zero crossing of the entropy curve naturally defines a cutoff temperature.
As a conservative choice, however, we set the accuracy limit at a temperature above
the downturn, namely $T/t\simeq 0.05$ for the examples in Fig.~\ref{FigS:SConverge}.
For higher doping, especially around quarter filling, the computation becomes even harder.
The lower temperature limit of accuracy therefore increases to $T/t\simeq 0.08$.
In Fig.~\ref{Fig:SContour}b of the main text, below this lower temperature limit of accuracy,
we replace the entropy data with linear extrapolations from the lowest accurate point to zero at $T=0$, and mark the inaccurate region by hatching.
In Fig.~\ref{FigS:SConverge}, the dashed lines exemplify this linear extrapolation for $\delta=1/12$ and $1/6$.

\subsection{Spin correlations}

\begin{figure}[H]
\includegraphics[width=1\linewidth]{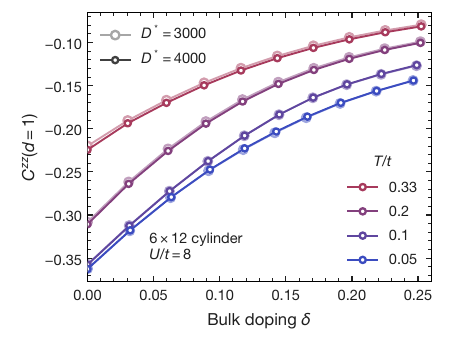}
\caption{\textbf{Convergence of the spin correlations.}
The nearest-neighbour spin correlation $C^{zz}(d=1)$ is shown as a function of doping
at several temperatures for $6\times 12$ cylinders with periodic boundary condition along $y$.
Results obtained with bond dimensions $D^*=3000$ and $4000$ are compared
and nearly coincide.
}
\label{FigS:SpinConverge}
\end{figure}

In Figs.~\ref{Fig:SysIso} and \ref{Fig:SysRes} of the main text,
we compare the experimental and computational results for the
nearest-neighbour spin correlation $C^{zz}(d=1)$.
We average the spin correlations and doping within the bulk, excluding the columns
$x=1,2,L_x-1,L_x$ to mitigate boundary effects.
In Fig.~\ref{FigS:SpinConverge}, we compare results computed with
bond dimensions $D^*=3000$ and $D^*=4000$.
We show $C^{zz}(d=1)$ as a function of doping for several temperatures.
The results for the two bond dimensions coincide well for all dopings and temperatures,
confirming that the spin-correlation results are well converged with respect to bond dimension over the temperature range of interest.

\subsection{Spatial standard deviation of the charge density}

\begin{figure}[H]
\includegraphics[width=.95\linewidth]{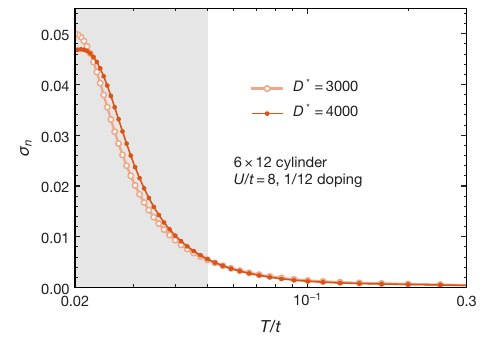}
\caption{\textbf{Convergence of the spatial charge modulations.}
The spatial standard deviation $\sigma_n$ of the charge density is shown
as a function of temperature $T/t$ at doping $\delta=1/12$.
Results obtained with bond dimensions $D^*=3000$ and $D^*=4000$ are compared.
The $D^*=4000$ curve is computed from the charge-density data in Fig.~\ref{FigS:nx}.
The data are well converged for $T/t\gtrsim 0.05$. In the grey-shaded region at
$T/t\lesssim 0.05$, the data are less well converged, but the difference between the two curves remains small.
}
\label{FigS:stdnConverge}
\end{figure}

In Fig.~\ref{Fig:PhaseDiagrams}a of the main text, we show the colour map of
the spatial standard deviation $\sigma_n$ of the charge density.
In Fig.~\ref{FigS:nx}, we also present the spatial charge-density
profile at various temperatures. These data extend down to $T/t=0.02$,
below the lower accuracy limit $T/t\simeq 0.05$ of the entropy data.
We therefore check their convergence with respect to bond dimension at low temperatures.
Fig.~\ref{FigS:stdnConverge} shows $\sigma_n$ as a function of $T/t$
for a $6\times 12$ system at doping $\delta=1/12$.
Results computed with $D^*=3000$ and $D^*=4000$ are compared.
The $D^*=4000$ result is computed directly from the spatial charge-density data in Fig.~\ref{FigS:nx}.
The two curves coincide well for $T/t\gtrsim 0.05$.
For $T/t\lesssim 0.05$, the data are not fully converged,
but the difference between the two curves is moderate.
The data quality is therefore sufficient for the colour-scale plot in Fig.~\ref{Fig:PhaseDiagrams}a,
which serves as a qualitative indication for the stripe-correlation regime.

\subsection{Magnetic susceptibility}

\begin{figure}[H]
\includegraphics[width=0.9\linewidth]{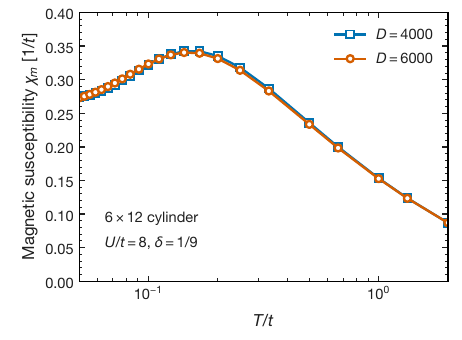}
\caption{\textbf{Convergence of the magnetic susceptibility.}
The magnetic susceptibility $\chi_\textrm{m}$ is shown as a function of temperature $T/t$
at doping $\delta=1/9$. Results obtained with bond dimensions $D=4000$ and $D=6000$ are compared.
The $D=6000$ data are the same as those shown for $\delta=0.111$ ($1/9$) in Fig.~\ref{FigS:Chi}.
The two curves coincide well, demonstrating good convergence.
}
\label{FigS:ChiConverge}
\end{figure}

As the magnetic field breaks the spin SU(2) symmetry,
the magnetic susceptibility $\chi_\textrm{m}$ in Fig.~\ref{FigS:Chi} is computed with
a smaller effective U(1) bond dimension than the other quantities ($D=6000$ versus $D\simeq 11000$).
However, we find that this quantity converges readily with increasing $D$.
As an example, Fig.~\ref{FigS:ChiConverge} shows $\chi_\textrm{m}$ as a function of $T/t$
for a $6\times 12$ system at doping $\delta=1/9$. Results for $D=4000$ and $D=6000$ are compared.
The $D=6000$ result is the same as the $\delta=0.111$ ($1/9$) curve in Fig.~\ref{FigS:Chi}.
The two curves coincide very well over the entire temperature range,
confirming good convergence of the $\chi_\textrm{m}$ data.

\section{Experimental platform}

The experimental platform is summarised in Fig.~\ref{Fig:SContour}d--f of the main text; further details of the experimental setup and parameter calibrations are provided in Ref.~\cite{FermiQP2026}.

We work with a spin-balanced mixture of the two lowest hyperfine states of \textsuperscript{6}Li, labelled $\ket{\uparrow}$ and $\ket{\downarrow}$.
The atoms are confined to a single layer of a vertical lattice with a spacing of \SI{3}{\micro\meter} and a vertical trap frequency of $\omega_z\approx2\pi\times\SI{24}{\kilo\hertz}$.
The in-plane square lattice is formed by fourfold interference of a single \SI{1064}{\nano\meter} beam in a bow-tie configuration, with lattice constant $a=\SI{752}{\nano\meter}$ and recoil energy $E_r=h\times\SI{14.65}{\kilo\hertz}$.
We operate in the fully interfering configuration, where band-structure calculations give $\bar{t}/h\approx\SI{600}{\hertz}$ and small longer-range tunnellings, $t'/t\approx0.03$ along the diagonals and $t''/t\approx-0.02$ between third-nearest neighbours along the lattice axes, so that the lattice realises the nearest-neighbour Hubbard model of Eq.~\eqref{Eq:Ham}.
The same calculation gives a residual tunnelling anisotropy of $t_x/t_y\approx0.9$ between the two lattice axes; throughout, $\bar{t}=(t_x+t_y)/2$ denotes the mean tunnelling.
The local potential is shaped with digital micromirror devices (DMDs) illuminated by incoherent \SI{638}{\nano\meter} light, blue-detuned from the Li D lines.
The DMDs compensate the harmonic envelope of the lattice beams and define either a homogeneous system bounded by a repulsive wall (Fig.~\ref{Fig:SysIso}a) or a central system surrounded by a reservoir with a tunable potential offset (Fig.~\ref{Fig:SysRes}a).

For detection we freeze the density distribution by ramping the in-plane lattice to $50\,E_r$ within \SI{50}{\micro\second}.
A magnetic field gradient then separates the two spin states vertically into two planes, which are imaged sequentially by Raman sideband cooling through a high-resolution objective ($\mathrm{NA}=0.65$).
Site occupations are reconstructed from the fluorescence images and combined into a per-site state: empty, $\ket{\uparrow}$, $\ket{\downarrow}$ or doubly occupied (Fig.~\ref{Fig:SContour}f).
The survival probability of an atom during imaging is about $98\,\%$ for both spin states.
Densities and spin correlations are corrected for these losses, for doublons imaged as holes ($2\,\%$) and for spin misidentification ($0.5\,\%$); the horizontal error bars in Figs.~\ref{Fig:SysIso} and \ref{Fig:SysRes} show the doping change for a $\pm0.5\,\%$ change of the survival probability and a $\pm1\,\%$ change of the doublon-to-hole conversion~\cite{FermiQP2026}.

\section{Experimental sequence}
\label{SecS:Sequence}
After evaporative cooling in a single-beam \SI{1070}{\nano\meter} optical dipole trap, the degenerate cloud is transferred into a single layer of the vertical lattice.
A final evaporation step in a through-objective dipole trap, assisted by a magnetic field gradient, produces the 2D Fermi gas whose atom number $N$ and entropy per particle $\tilde{s}_\textrm{ini}$ enter Eqs.~\eqref{Eq:SysRes1} and \eqref{Eq:SysRes2}.
For the isolated system the target doping is set by $N$, which we vary through the final trap depth of the gradient-assisted evaporation.
We then ramp up the in-plane lattice within \SI{50}{\milli\second} while ramping down the through-objective trap, and simultaneously ramp on the DMD potentials, which shapes the cloud into the isolated system or the system--reservoir configuration.
For the system--reservoir setup the doping of the system is tuned by the potential offset between system and reservoir.
At a magnetic field of \SI{620}{G} the on-site interaction is $U/h\approx\SI{4.8}{\kilo\hertz}$, giving $U/\bar{t}\approx8$ at the final lattice depth.
Directly after the ramp, without additional hold time, we freeze the atoms and image them as described above.
The ramp lasts about 30 tunnelling times $h/\bar{t}\approx\SI{1.7}{\milli\second}$, so that the preparation is close to adiabatic, the premise of the isentropic description in the main text.

\section{Long-range spin correlations at half filling}
\label{SecS:LongRange}

\begin{figure}[bthp]
\includegraphics[width=1\linewidth]{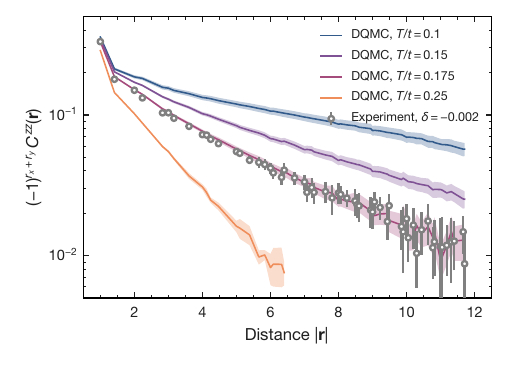}
\caption{\textbf{Long-range spin correlations at half filling.}
Staggered spin correlation $(-1)^{r_x+r_y}C^{zz}(\mathbf{r})$, averaged over shells of equal $|\mathbf{r}|$, in the central $12\times12$ sites of the system--reservoir configuration at $\delta=-0.002\pm0.005$ (circles), compared with DQMC for a $16\times16$ lattice with open boundaries at $U/t=8$ and $\delta=0$, evaluated on the same central sites (lines; bands: s.e.m., curves end where the signal drops below three s.e.m.).
}
\label{FigS:LongRange}
\end{figure}

The nearest-neighbour correlation used for thermometry in the main text is a local quantity.
As an independent check, Fig.~\ref{FigS:LongRange} shows the spin correlations at half filling up to $|\mathbf{r}|=12$ for the system--reservoir configuration of Fig.~\ref{Fig:SysRes}, compared with determinant quantum Monte Carlo (DQMC) at $U/t=8$.
To compare like with like, both the data and a $16\times16$ open-boundary DQMC calculation are evaluated on their central $12\times12$ sites, away from the edges.
The measured correlations follow the $T/t=0.175$ curve over the whole range of distances.
Inverting each shell on the DQMC temperature series gives $T/t\approx0.17$ from the nearest neighbours and $T/t\approx0.18$ from $2\leq|\mathbf{r}|\leq10$, without a trend with distance.
The long-range correlations are thus consistent with the temperature obtained from $C^{zz}(d=1)$.

\section{Particle-hole asymmetry of the accessible temperature}
The entropy landscape $s(T,\delta)$ of Fig.~\ref{Fig:SContour}b is particle-hole
symmetric, but the map of accessible temperatures at fixed entropy per particle,
Fig.~\ref{Fig:SysIso}b, is not.
The reason is that the experimental control parameter is the entropy \emph{per particle},
$\tilde{s}$, rather than the entropy per site.
Doublon doping requires a larger total atom number and therefore carries a larger total
initial entropy in the 2D Fermi gas stage.
At fixed $\tilde{s}$, doublon doping consequently yields a slightly hotter system than hole
doping at the same $\abs{\delta}$ ($T/t\approx0.15$ instead of $0.10$ at $\abs{\delta}=0.15$ for $\tilde{s}=0.4\,k_\mathrm{B}$, Fig.~\ref{Fig:SysIso}b).

\begin{figure}[bthp]
\includegraphics[width=1\linewidth]{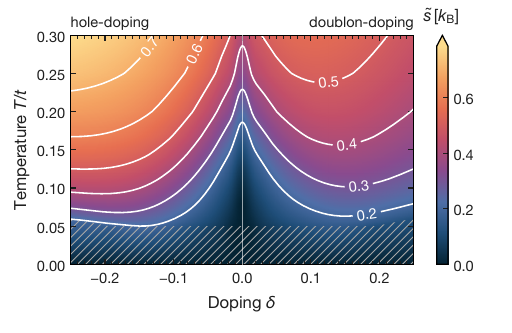}
\caption{\textbf{Landscape of entropy per particle.}
The entropy per particle $\tilde{s}(T,\delta)=s(T,\delta)/(1+\delta)$ is shown
as a function of temperature $T$ and doping $\delta$.
The entropy data is averaged over periodic and antiperiodic transverse boundary conditions.
In the hatched regions on both sides of half filling, $\tilde{s}$ is extrapolated linearly
from the doping-dependent accuracy limit to zero at $T=0$.
The hole-doping ($\delta<0$) and doublon-doping ($\delta>0$) sides are asymmetric.
Solid white lines indicate constant-$\tilde{s}$ contours, which are not standard isentropes.
}
\label{FigS:SperParticle}
\end{figure}

This particle-hole asymmetry is illustrated directly in Fig.~\ref{FigS:SperParticle},
which shows the landscape of $\tilde{s}(T,\delta) = s(T,\delta)/(1+\delta)$
on both the hole-doping ($\delta<0$) and doublon-doping ($\delta>0$) sides.
The constant-$\tilde{s}$ contours are shown as white lines; however, they are not
standard isentropes.
These contours indicate the resulting temperature for a target doping at a given $\tilde{s}$.
A key feature of Fig.~\ref{Fig:SContour}b persists here: upon doping away from half filling,
the constant-$\tilde{s}$ contours also drop rapidly towards lower temperatures.
However, the two sides are no longer symmetric. For the same $|\delta|$,
the contour on the doublon-doping side is slightly higher than that on the hole-doping side.

\end{document}